\documentclass[aps,prb,reprint,longbibliography,groupedaddress,amsmath,amssymb]{revtex4-2}
\usepackage{graphicx}
\usepackage{bm}
\usepackage[hidelinks]{hyperref}
\graphicspath{{figures/}}

\begin{document}

\title{Tunable Quantum Hyperuniformity in Stacked Quasiperiodic Chains}
\author{Masaru Hitomi}
\email[Contact author: ]{masaru.hitomi.e5@tohoku.ac.jp}
\affiliation{Graduate School of Information Sciences, Tohoku University, Sendai 980-8579, Japan}

\date{\today}

\begin{abstract}
  Coupling can change the quantum hyperuniformity class of systems that share the same class in isolation.
  We demonstrate this control in two stacked Aubry--Andr\'e chains, each in the localized class-I regime.
  Interchain hopping and relative potential phase produce scaling characteristic of classes II and III in finite systems.
  An effective chain identifies changes in both the onsite potential and hopping; potential averaging alone misses the class changes at representative points.
  The structure factor predicts logarithmic number fluctuations quantitatively in class II and growing fluctuations qualitatively in the sublinear regime.
\end{abstract}
\maketitle

\textit{Introduction---}
Hyperuniformity (HU) characterizes the suppression of long-wavelength density fluctuations in periodic, quasiperiodic, and certain disordered systems~\cite{Torquato2003Density,Torquato2018Hyperuniform}.
Examples include avian photoreceptor mosaics~\cite{Jiao2014Avian}, driven emulsions~\cite{Weijs2015Emulsions}, and photonic materials with isotropic band gaps~\cite{Man2013Photonic}.
Can coupling change the hyperuniformity class of systems whose constituents belong to the same class?
For quantum systems, this question concerns the connected correlations of the many-body ground state.
In the Aubry--Andr\'e model, quantum hyperuniformity distinguishes localized, extended, and critical states and is sensitive to spectral gaps~\cite{Jeon2026QuantumHU}.
Here we address this question by controlling the coupling and relative potential alignment of two quasiperiodic chains.

\begin{figure}[t]
  \centering
  \includegraphics[width=\columnwidth]{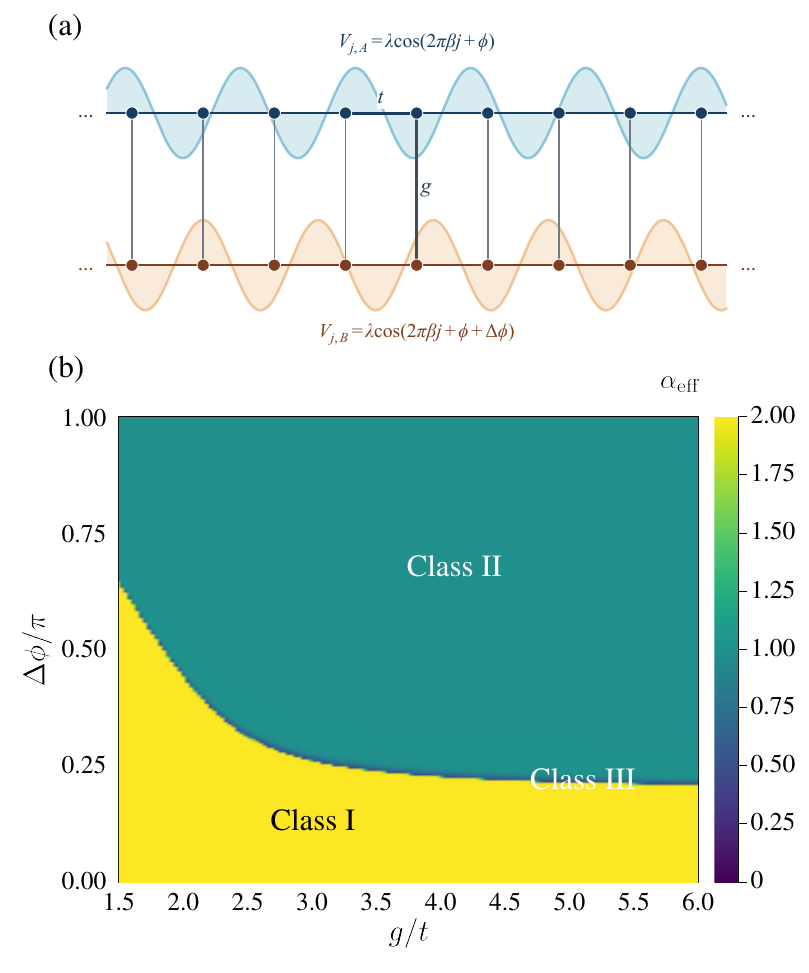}
  \caption{(a) Stacked Aubry--Andr\'e chains with intrachain hopping $t$, interchain hopping $g$, and relative potential phase $\Delta\phi$.
  (b) Phase diagram of $\alpha_{\mathrm{eff}}$. The horizontal and vertical axes show $g/t$ and $\Delta\phi/\pi$, respectively, for $g/t>1.5$ at $\lambda/t=2.10$.
  Colors indicate the exponent from $m=1,\ldots,4$.
    }
  \label{fig:model}
\end{figure}

In stacked quasiperiodic systems, relative alignment and interlayer coupling can change the electronic states.
The discovery of superconductivity in magic-angle twisted bilayer graphene shows how stacking can change electronic properties~\cite{Cao2018Superconductivity}.
At $30^{\circ}$, experiments realize graphene quasicrystals with strong interlayer coupling~\cite{Ahn2018Dirac,Yao2018Quasicrystalline}, while theory identifies resonant quasicrystalline electronic states arising from this coupling~\cite{Moon2019Quasicrystalline,Hitomi2026Landau}.
These studies motivate using interlayer hybridization to control quantum density fluctuations in a simpler quasiperiodic setting.
Coupled Aubry--Andr\'e chains offer such a model: previous work has established localization transitions and coexistence of localized and extended states, including mobility edges under suitable conditions~\cite{Rossignolo2019Coupled,Li2020Mobility}.
Our focus is how hybridization changes the long-wavelength fluctuations of the occupied many-body state.

In this Letter, we couple two Aubry--Andr\'e chains that are localized and belong to class I in isolation.
Varying the interchain hopping and relative potential phase gives small-wave-number scaling characteristic of classes I, II, and III in finite systems.
An effective single-chain model identifies a hopping modulation induced by hybridization that is needed to explain the class changes at representative points.
We also examine layer-resolved correlations and particle-number fluctuations.

\textit{Model and observables---}
The stacked chains form a two-chain Aubry--Andr\'e ladder of noninteracting spinless fermions, with $L$ rungs and two sites per rung labeled by $a=A,B$, as illustrated in Fig.~\ref{fig:model}(a).
The Hamiltonian is
\begin{equation}
  \begin{aligned}
    H={}&-t\sum_{j=0}^{L-1}\sum_{a=A,B}
    \left(c^{\dagger}_{j+1,a}c_{j,a}+\mathrm{H.c.}\right)\\
    &+g\sum_{j=0}^{L-1}
    \left(c^{\dagger}_{j,A}c_{j,B}+\mathrm{H.c.}\right)\\
    &+\sum_{j=0}^{L-1}\sum_{a=A,B}V_{j,a}n_{j,a},
  \end{aligned}
  \label{eq:hamiltonian}
\end{equation}
where $c^{\dagger}_{j,a}$ ($c_{j,a}$) is a creation (annihilation) operator on site $j$ of chain $a$, $n_{j,a}=c^{\dagger}_{j,a}c_{j,a}$, $t>0$ is the nearest-neighbor intrachain hopping, and $g\geq0$ is the interchain hopping between sites on the same rung.
The onsite potentials are
\begin{equation}
  \begin{aligned}
    V_{j,A}&=\lambda\cos(2\pi\beta j+\phi),\\
    V_{j,B}&=\lambda\cos(2\pi\beta j+\phi+\Delta\phi),
  \end{aligned}
  \label{eq:potential}
\end{equation}
with a common amplitude $\lambda\geq0$ and incommensurate wave number $\beta$.
We fix the common phase offset to $\phi=0$; $\Delta\phi$ is the relative potential phase, defined modulo $2\pi$.
Thus, $\Delta\phi=0$ corresponds to identical potentials on the two chains, while $\Delta\phi=\pi$ gives $V_{j,B}=-V_{j,A}$.
We use $t$ as the energy unit and set the intrachain lattice spacing to unity.

In the quasiperiodic limit, we take $\beta=(\sqrt{5}-1)/2$.
For finite-size calculations, we use Fibonacci approximants, $L=F_n$ and $\beta=F_{n-1}/F_n$, where $F_n$ denotes the $n$th Fibonacci number.
Periodic boundary conditions, $c_{j+L,a}=c_{j,a}$, make the rational approximant periodic on the finite ladder.
At zero temperature, the many-body ground state is obtained by occupying the $N_{\mathrm e}$ lowest single-particle levels.
We define the filling fraction as
\begin{equation}
  \nu=\frac{N_{\mathrm e}}{2L}.
  \label{eq:filling}
\end{equation}

We focus on $\lambda/t>2$, where each isolated chain is in the localized regime~\cite{Liu1988Aubry}.

HU characterizes the anomalous suppression of density fluctuations on large length scales, as signaled by a structure factor that vanishes in the long-wavelength limit~\cite{Torquato2003Density,Torquato2018Hyperuniform}.
Following Ref.~\cite{Jeon2026QuantumHU}, we apply this concept to intrinsic quantum density fluctuations about the local mean density.
For the ladder, we therefore consider the connected density structure factor,
\begin{equation}
  S_Q(q)=\frac{1}{L}\sum_{j,k=0}^{L-1}e^{-\mathrm{i}q(j-k)}
  \langle\delta N_j\delta N_k\rangle,
  \label{eq:quantum-structure-factor}
\end{equation}
where $N_j=n_{j,A}+n_{j,B}$ is the total density on rung $j$, $\delta N_j=N_j-\langle N_j\rangle$, and $\langle\cdots\rangle$ denotes the ground-state expectation value.
Static spatial variations of $\langle N_j\rangle$ are excluded from this connected quantity.
Quantum hyperuniformity is defined by $S_Q(q)\to0$ as $q\to0$ in the thermodynamic limit.
For a small-wave-number power law $S_Q(q)\propto|q|^{\alpha}$, the exponent distinguishes three HU classes: class I for $\alpha>1$, class II for $\alpha=1$, and class III for $0<\alpha<1$~\cite{Torquato2018Hyperuniform,Jeon2026QuantumHU}.
Thus, the structure factor vanishes faster than linearly, linearly, or more slowly than linearly in classes I, II, and III, respectively; all three classes are hyperuniform.

For $g=0$, the ladder separates into two independent Aubry--Andr\'e chains.
In the localized regime $\lambda/t>2$, the connected structure factor of each chain scales as $q^2$ at small $q$, yielding class-I quantum hyperuniformity even when the Fermi level does not lie in a spectral gap~\cite{Jeon2026QuantumHU}.
In a product ground state of the decoupled chains, interchain connected density correlations vanish.
Consequently,
\begin{equation}
  S_Q(q)\big|_{g=0}=S_{Q,A}(q)+S_{Q,B}(q)\propto q^2,
  \label{eq:decoupled-structure-factor}
\end{equation}
where $S_{Q,a}(q)$ is the connected structure factor of chain $a$, normalized by its length $L$.
Thus, the decoupled ladder also belongs to class I.
This provides a reference state for examining whether interchain hopping $g/t$ and the relative phase $\Delta\phi$ can change the quantum-hyperuniformity class of the coupled system.

For numerical evaluation, we diagonalize the $2L\times2L$ single-particle Hamiltonian.
Let $u_{\mu}(i)$ denote a normalized eigenvector with energy $\varepsilon_{\mu}$, ordered by increasing energy, where $i=(j,a)$ is a composite site index.
The one-particle correlation matrix is the occupied-state projector,
\begin{equation}
  P_{ii'}\equiv\langle c_{i'}^{\dagger}c_i\rangle
  =\sum_{\mu=1}^{N_{\mathrm e}}u_{\mu}(i)u_{\mu}^{*}(i'),
  \qquad P^2=P.
  \label{eq:projector}
\end{equation}
Wick's theorem gives the connected site-density correlator~\cite{Jeon2026QuantumHU},
\begin{equation}
  \langle\delta n_i\delta n_{i'}\rangle
  =\delta_{ii'}P_{ii}-|P_{ii'}|^2.
  \label{eq:wick-density}
\end{equation}
Summing over both legs in Eq.~\eqref{eq:quantum-structure-factor} therefore yields
\begin{equation}
  S_Q(q)=\frac{1}{L}\operatorname{Tr}
  \left[P e^{-\mathrm{i}qX}(1-P)e^{\mathrm{i}qX}\right],
  \label{eq:projector-structure-factor}
\end{equation}
where $X_{(j,a),(k,b)}=j\delta_{jk}\delta_{ab}$ assigns the same longitudinal coordinate to the two sites of each rung.
The normalization is per rung, $1/L$, rather than per orbital.

For periodic boundaries we evaluate $q_m=2\pi m/L$ with integer $m\geq1$.
To avoid subtracting nearly equal terms at small $q$, we use the equivalent nonnegative expression
\begin{equation}
  \begin{aligned}
    W_d&=\sum_{j=0}^{L-1}\sum_{a,b=A,B}
    |P_{(j,a),(j-d,b)}|^2,\\
    S_Q(q_m)&=\frac{2}{L}\sum_{d=0}^{L-1}
    W_d\sin^2\!\left(\frac{\pi m d}{L}\right),
  \end{aligned}
  \label{eq:stable-structure-factor}
\end{equation}
where site indices are taken modulo $L$.
The derivation and the equivalent hole-projector expression are given in the Supplemental Material \cite{SupplementalMaterial}.
Following the Fibonacci-approximant approach of Ref.~\cite{Jeon2026QuantumHU}, the main-text calculations use $L=17711$ and $\beta=10946/17711$, with $\lambda/t=2.10$, $N_{\mathrm e}=26574$ ($\nu\simeq0.75021$).
We extract the small-$q$ exponent by an unweighted least-squares fit,
\begin{equation}
  \ln S_Q(q_m)=b+\alpha_{\mathrm{eff}}\ln q_m,
  \qquad m=1,\ldots,4.
  \label{eq:effective-exponent}
\end{equation}
The class assignments below refer to this small-$q$ scaling at the specified system size.
High-precision iterations with independent precision, initial-basis rotation, and shift settings resolve all Fermi-level ambiguities in the grid of Fig.~\ref{fig:model}(b).

\textit{Results and discussion---}
Figure~\ref{fig:model}(b) summarizes the dependence of $\alpha_{\mathrm{eff}}$ on $g/t$ and $\Delta\phi$ for $1.5<g/t\leq6$ and $0\leq\Delta\phi\leq\pi$.
At weaker coupling, small spectral gaps can make the apparent HU class sensitive to system size.
We therefore focus on the main class-I/class-II boundary and the intervening sublinear regime at stronger coupling, where we test representative points across several sizes.
The independent-chain reference ($g=0$, not shown) gives $\alpha_{\mathrm{eff}}=2$, whereas coupling permits both linear and sublinear small-$q$ structure factors.
At fixed $g/t=3.25$, for example, changing $\Delta\phi/\pi$ from $0.225$ to $0.250$ and $0.500$ gives $\alpha_{\mathrm{eff}}=2$, $0.565$, and $1$, respectively, representing classes I, III, and II.
For the class-III representative, the principal-window exponent remains below one at $L=10946$, $17711$, and $28657$ at fixed target filling.
We identify this sublinear regime as class III; size, fitting-window, and particle-number checks, together with the limitations of this assignment, are discussed in the Supplemental Material~\cite{SupplementalMaterial}.
This means that the relative potential alignment controls the collective fluctuations of chains that are localized in isolation.

To identify the mechanism, we transform to the bonding and antibonding basis.
With $\theta_j=2\pi\beta j+\phi+\Delta\phi/2$, the onsite matrix becomes $V_+(j)I+g\sigma_z+v_j\sigma_x$, where
\begin{equation}
  \begin{aligned}
    V_+(j)&=\lambda\cos(\Delta\phi/2)\cos\theta_j,\\
    v_j&=\lambda\sin(\Delta\phi/2)\sin\theta_j.
  \end{aligned}
  \label{eq:branch-potentials}
\end{equation}
For $\Delta\phi=0$, the branches decouple exactly into two AA chains shifted by $\pm g$, preserving class I.
For large $g$, the leading intrabranch potential has amplitude $\lambda_{\mathrm{eff}}=\lambda\cos(\Delta\phi/2)$.
Its reduction provides a simple route out of the localized regime, but does not by itself account for the observed class changes.

Diagonalizing the onsite matrix locally and projecting onto its upper branch gives
\begin{equation}
  \begin{aligned}
    H_{\mathrm{eff}}={}&-\sum_j t_j^{\mathrm{eff}}
    (d_{j+1}^{\dagger}d_j+\mathrm{H.c.})\\
    &+\sum_j\left[V_+(j)+\frac{v_j^2}{2g}\right]d_j^{\dagger}d_j,\\
    t_j^{\mathrm{eff}}={}&t\left[1-
    \frac{(v_{j+1}-v_j)^2}{8g^2}\right],
  \end{aligned}
  \label{eq:effective-hamiltonian}
\end{equation}
with the constant branch energy $g$ omitted.
The onsite correction introduces a second harmonic, while the hopping correction follows from the overlap of neighboring local branch eigenvectors, $\cos[(\eta_{j+1}-\eta_j)/2]$, with $\eta_j=\arctan(v_j/g)$.
Equation~\eqref{eq:effective-hamiltonian} retains the leading corrections from this projection and neglects higher-order virtual transitions between branches.
At the coupled representative points tested here, the lower $L$ levels form a filled, spectrally separated branch; the effective upper chain therefore contains $N_{\mathrm e}-L=8863$ particles.
The projection, its neglected terms, and the density-observable mapping are derived in the Supplemental Material~\cite{SupplementalMaterial}.

\begin{figure}[t]
  \centering
  \includegraphics[width=\columnwidth]{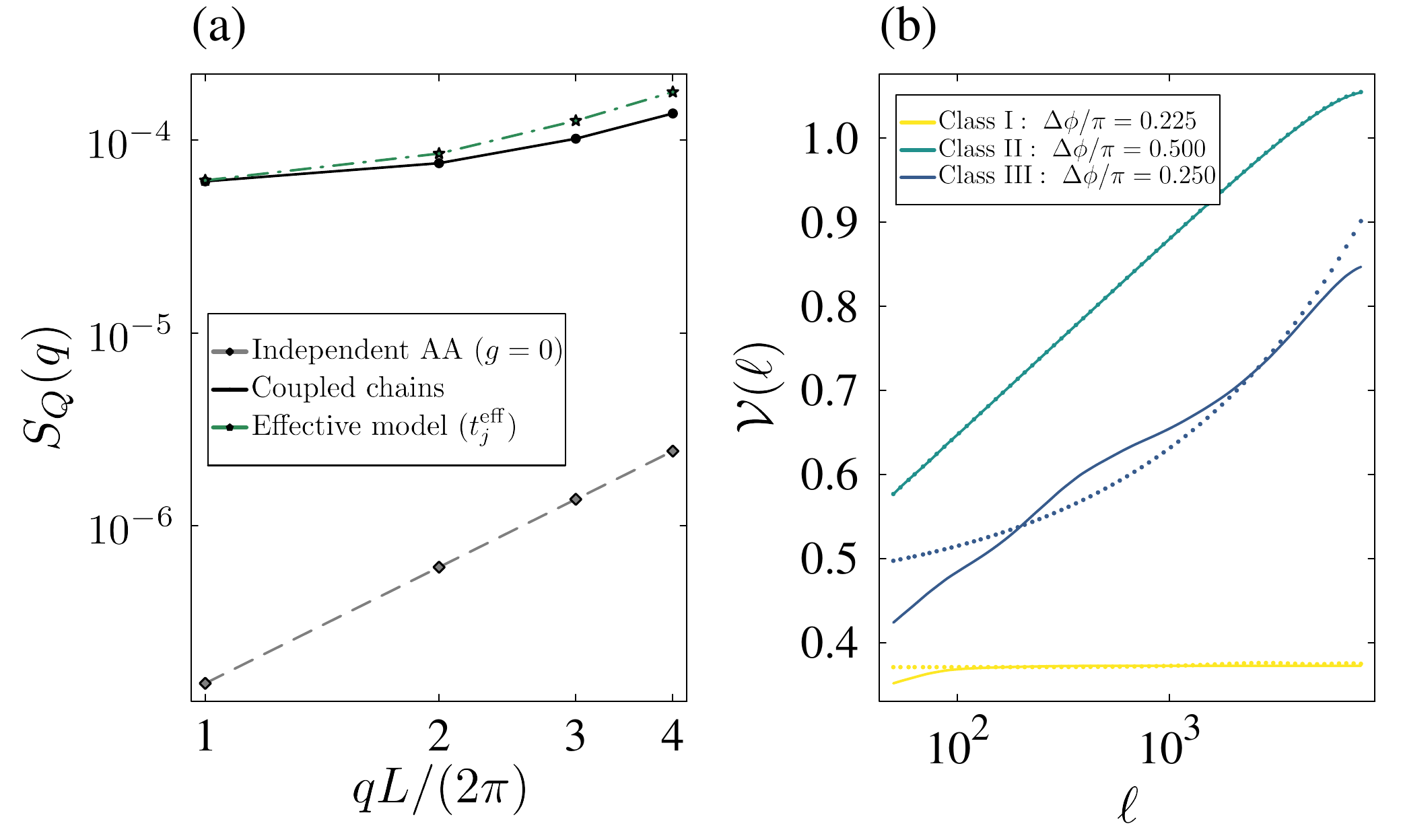}
  \caption{(a) Connected structure factor at $\Delta\phi/\pi=0.250$: independent AA chains ($g=0$), the coupled ladder at $g/t=3.25$, and the hopping-corrected effective model of Eq.~\eqref{eq:effective-hamiltonian}.
  The ladder and independent chains contain $N_{\mathrm e}=26574$ particles; the effective chain contains $N_{\mathrm e}-L=8863$, with the common normalization $1/L$.
  (b) Particle-number variance at $g/t=3.25$ for $\Delta\phi/\pi=0.225$, $0.500$, and $0.250$ (classes I, II, and III).
  Solid curves show the calculated variance; dots show predictions with additive constants matched at $\ell=1000$ (I) or $200$ (II and III).
    }
  \label{fig:effective}
\end{figure}

Comparing successive effective approximations shows the effect of the hopping modulation (see the Supplemental Material~\cite{SupplementalMaterial} for the potential-only comparisons).
At $(g/t,\Delta\phi/\pi) =(3.25,0.225)$, the reduced-amplitude AA model gives $\alpha_{\mathrm{eff}} \sim 1$, essentially unchanged by the second harmonic, whereas Eq.~\eqref{eq:effective-hamiltonian} gives about $2$ in agreement with the full ladder.
At $(6,0.200)$, the same correction changes the prediction from $0.579$ in the reduced-amplitude AA model to $1.991$, compared with $1.991$ for the ladder.
At $(3.25,0.250)$, Fig.~\ref{fig:effective}(a) contrasts the independent chains with the coupled ladder and the hopping-corrected model.
The agreement is qualitative near this class-III point, rather than a precise prediction of the exponent or amplitude.
For these representative points, the hopping correction is needed to reproduce the change in scaling; potential averaging alone is insufficient.
The strong-coupling description is not intended to resolve the weak-coupling structure of the full map.

To separate intralayer and interlayer contributions, define $S_{ab}(q)=L^{-1}\sum_{jk}e^{-iq(j-k)} \langle\delta n_{j,a}\delta n_{k,b}\rangle$ and $F_{ab}(q)=S_{ab}(q)-S_{ab}(0)$.
Since interchain hopping permits particle exchange between layers while conserving the total number,
\begin{equation}
  \begin{aligned}
    S_{AA}(q)&=c+F_{AA}(q),\quad S_{BB}(q)=c+F_{BB}(q),\\
    2\operatorname{Re}S_{AB}(q)&=-2c+2\operatorname{Re}F_{AB}(q),
  \end{aligned}
  \label{eq:layer-decomposition}
\end{equation}
where $c=S_{AA}(0)=S_{BB}(0)$ measures whole-layer number fluctuations per rung.
The constant intralayer contributions cancel against the interlayer covariance in $S_Q$.
At $(g/t,\Delta\phi/\pi)=(3.25,0.250)$, $c=0.12266$; after subtracting these constants, the three contributions have approximately the ratio $1:1:2$ and share the exponent $0.565$.
Thus, the sublinear scaling reflects correlations shared by the hybridized layers, rather than cancellation between different scaling exponents.
The constant-term cancellation also occurs in classes I and II.

To connect this momentum-space description with real-space fluctuations, we consider the position-averaged quantum variance $\mathcal V(\ell)=L^{-1}\sum_x\langle(\delta\mathcal N_{x,\ell})^2\rangle$, where $\mathcal N_{x,\ell}=\sum_{j=x}^{x+\ell-1}N_j$ includes both layers.
It obeys the exact relation
\begin{equation}
  \mathcal V(\ell)=\frac{1}{L}\sum_{q_m\ne0}S_Q(q_m)
  \frac{\sin^2(\ell q_m/2)}{\sin^2(q_m/2)},
  \label{eq:number-variance}
\end{equation}
with the sum over the nonzero momenta of the ring.
Derivations of the layer decomposition, the finite-ring variance, and its long-wavelength scaling are provided in the Supplemental Material~\cite{SupplementalMaterial}.
Consequently, the constant layer contributions produce terms $c\ell$ in each layer variance and $-2c\ell$ in twice the covariance, which cancel in the total.
The remaining variance saturates for the class-I representatives and grows for classes II and III [Fig.~\ref{fig:effective}(b)].
For $S_Q(q)\simeq A|q|$, the expected logarithmic growth has coefficient $2A/\pi$ \cite{Torquato2018Hyperuniform}.
Extracting $A$ from $m=1,\ldots,4$ and using the ring form $(2A/\pi)\ln\sin(\pi\ell/L)+B$ predicts $\mathcal V(4000)-\mathcal V(2000)$ within $0.2\%$ at $(g/t,\Delta\phi/\pi)=(3.25,0.500)$ and $(6,0.500)$, without refitting the growth coefficient.
For the class-III point $(3.25,0.250)$, the power-law prediction $\mathcal V(\ell)\sim\ell^{1-\alpha_{\mathrm{eff}}}$ predicts continued growth, but its amplitude inferred from $S_Q$ overestimates the same increment by about $20\%$ and the agreement depends on the interval range.
These results do not imply a single power law over all window lengths.

\textit{Conclusion---}
Coupling two class-I quasiperiodic chains provides a way to control the quantum hyperuniformity of their combined ground state.
Interchain hopping and relative potential phase produce finite-size scaling characteristic of classes I, II, and III.
The effective chain shows why potential averaging alone is insufficient: hybridization also changes the intrachain hopping.
Layer-resolved correlations show how interlayer covariance cancels the constant contributions from particle exchange between layers.
The structure factor also predicts the logarithmic growth of particle-number variance quantitatively at the class-II representative points, while the sublinear case shows deviations from a single power-law prediction.
These results motivate studying quantum hyperuniformity in stacks of two-dimensional layers as a possible measure of how interlayer coupling changes collective density fluctuations.

\section*{Data Availability}
The data supporting the findings of this study are available from the author upon reasonable request.

\section*{AI Use Disclosure}
OpenAI ChatGPT/Codex was used to assist in developing programs for numerical calculations and verification and in revising the manuscript draft.
The author is responsible for verifying the code, numerical results, and scientific content.

\bibliography{references}
\end{document}


\makeatletter
\renewcommand{\fnum@figure}{\figurename~\thefigure}
\makeatother
\title{Supplemental Material for ``Tunable Quantum Hyperuniformity in Stacked Quasiperiodic Chains''}
\author{Masaru Hitomi}
\affiliation{Graduate School of Information Sciences, Tohoku University, Sendai 980-8579, Japan}
\date{\today}
\maketitle

This material documents the numerical conditions and finite-size checks, then derives the effective-chain description and the formulas for structure factors, layer-resolved correlations, and number fluctuations.
We use the Hamiltonian and notation of the main text: $t>0$ is the intrachain hopping, $g\geq0$ the rung hopping, and $\Delta\phi$ the relative potential phase.
Energies are in units of $t$ and the longitudinal lattice spacing is one.

\section{Numerical conditions and finite-size checks}
\label{sec:finite-size}

\subsection{Common conditions and exponent extraction}
The main-text map and effective-model comparisons use $L=17711$, $\beta=10946/17711$, and $N_{\mathrm e}=26574$.
For the size checks we calculate the full ladder at $\lambda/t=2.10$ and $g/t=3.25$, with representative points A, B, and C defined by $\Delta\phi/\pi=0.225$, $0.500$, and $0.250$, respectively.
We impose periodic boundary conditions without phase averaging.
At zero temperature the lowest $N_{\mathrm e}$ levels are occupied.
The target filling and integer particle number are
\begin{equation}
  \nu_0=\frac{26574}{2\times17711},\qquad
  N_{\mathrm e}(L)=\left\lfloor 2L\nu_0+\frac12\right\rfloor .
  \label{eq:target-filling}
\end{equation}
The rounding is performed with rational arithmetic; $\nu_0$ is not replaced by $3/4$.
We use the consecutive Fibonacci sizes $L=4181,6765,10946,17711,28657$, with $\beta=F_{n-1}/F_n$ for $L=F_n$.
Equation~\eqref{eq:target-filling} fixes the particle number at each size and reproduces $N_{\mathrm e}=26574$ at $L=17711$.
The filling deviation satisfies $|N_{\mathrm e}/(2L)-\nu_0|\leq1/(4L)$; its largest magnitude among these sizes is $3.24\times10^{-5}$.

We evaluate the total-rung connected structure factor with the $1/L$ normalization of the main text and the nonnegative projector formula derived in Sec.~\ref{sec:numerics}.
The phase map is sampled at intervals $\Delta(g/t)=0.03$ and $\Delta(\Delta\phi/\pi)=0.005$.
Near-degenerate Fermi levels in that map are refined by adaptive 256-, 512-, and 1024-bit subspace iterations with independent shifts and initial-basis rotations; the integrated map has no unresolved points.
The unresolved cases below concern the separate size and particle-number checks.
Modes $m=1,\ldots,64$ are retained at $q_m=2\pi m/L$.
Unweighted fits of $\ln S_Q$ against $\ln q$ give $\alpha_{\mathrm{eff}}$ and a free intercept.
The principal window is $m=1{:}4$; $m=2{:}8$ and $4{:}12$ test window dependence.
Fixed mode windows move to smaller physical wavevectors as $L$ increases.

For these size checks, a Fermi level is unresolved if
\begin{equation}
  \delta_F=\varepsilon_{N_{\mathrm e}+1}-\varepsilon_{N_{\mathrm e}}
  \leq\max(10^{-10}t,10r_{\max}),
  \label{eq:fermi-check}
\end{equation}
where $r_{\max}$ is the maximum eigenvector-residual norm used in the case diagnostics.
Residuals, orthogonality, and projector consistency are checked before classification.
Unresolved results are retained as reference values, not assigned a HU class.
This applies to B at $L=4181$ and $10946$, and to C at $L=28657$ with $N_{\mathrm e}-1$.

\subsection{Evidence for finite-size class III behavior}
\begin{figure}[tbp]
  \centering
  \includegraphics[width=\textwidth]{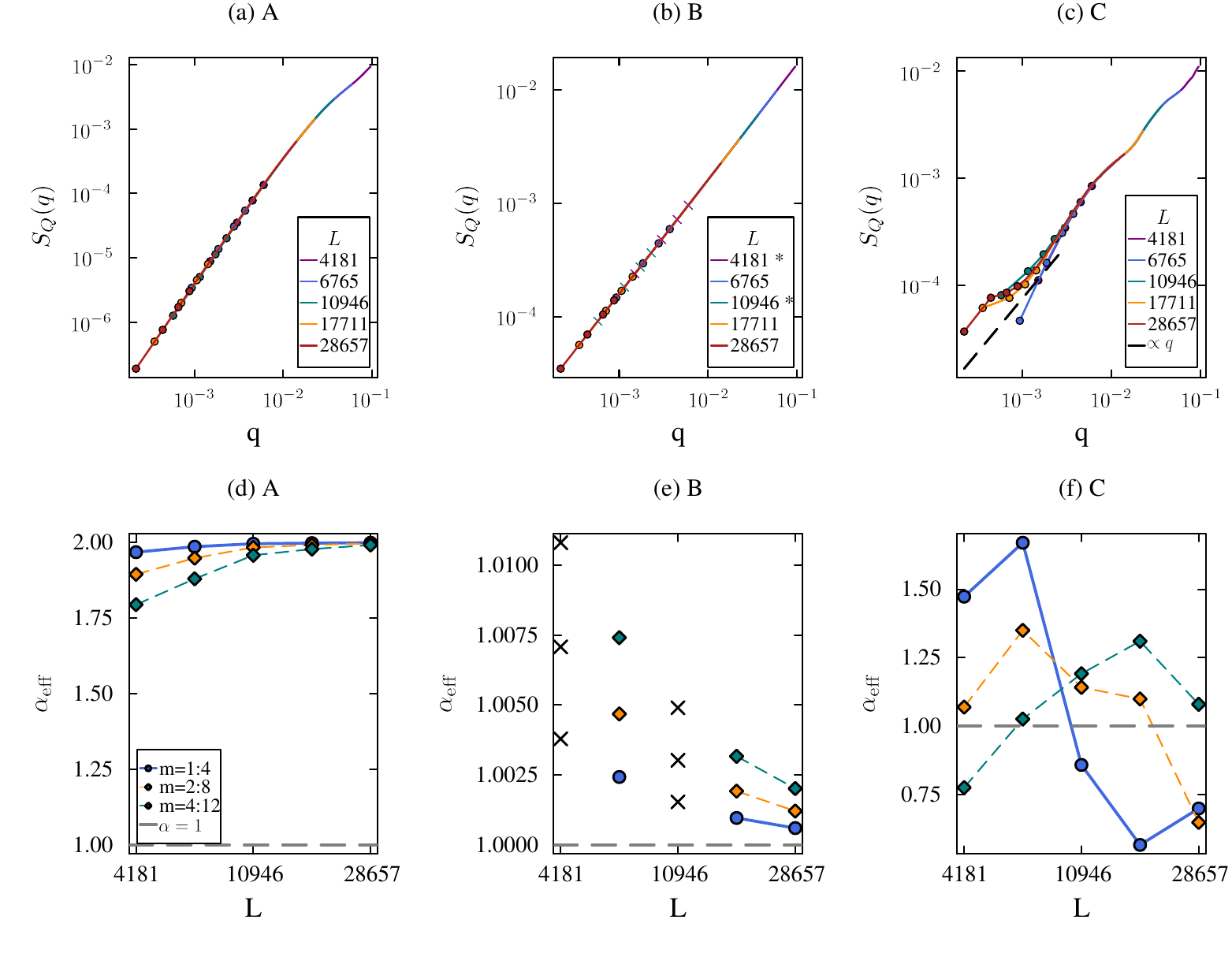}
  \caption{Size and wavevector-window dependence.
  (a--c) $S_Q(q_m)$ for A, B, and C, with $m=1,\ldots,64$.
  Circles highlight the principal window $m=1{:}4$; asterisks in the legend and crosses mark unresolved results.
  The dashed line in (c) is proportional to $q$, with arbitrary normalization, and is not a fit.
  (d--f) Effective exponents for the indicated windows; thick solid curves denote $m=1{:}4$ and thin dashed curves the comparison windows.
  The horizontal line marks $\alpha=1$.
  Unresolved exponents are shown as black crosses and are not connected to resolved values.
  Other connecting lines are guides to the eye.}
  \label{fig:size-windows}
\end{figure}

\begin{figure}[tbp]
  \centering
  \includegraphics[width=\textwidth]{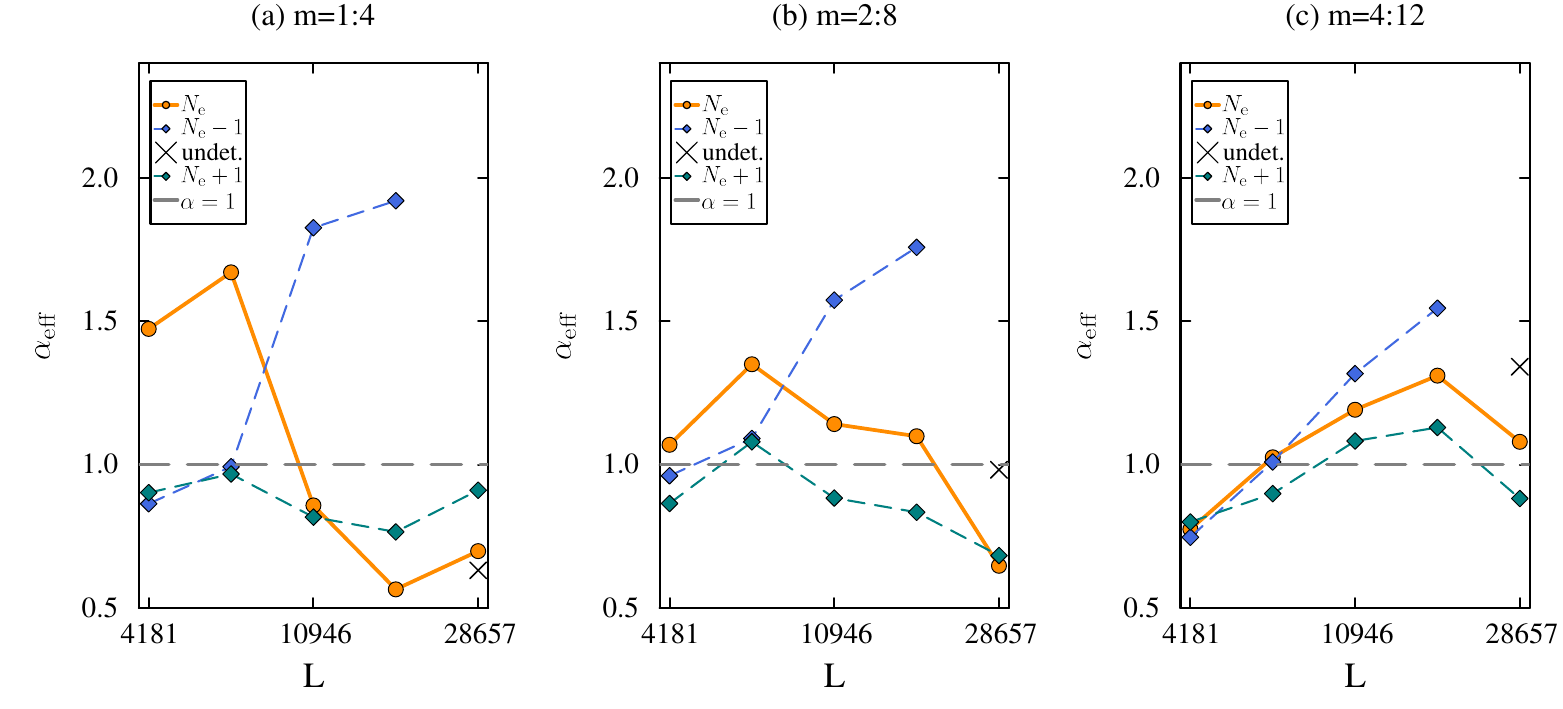}
  \caption{Particle-number sensitivity at C.
  Effective exponents for the central $N_{\mathrm e}(L)$ (thick solid) and $N_{\mathrm e}(L)\pm1$ (thin dashed), for the three indicated wavevector windows.
  The horizontal line marks $\alpha=1$.
  Black crosses denote the unresolved $N_{\mathrm e}-1$ result at $L=28657$ and are excluded from connecting lines and HU assignments.
  The central filling is not replaced by a particle-number average.
  The comparison shows the sensitivity of the finite-size classification to filling and fitting window.}
  \label{fig:filling-windows}
\end{figure}

Figure~\ref{fig:size-windows} compares the three representative points.
For C, the principal-window exponents are $0.8574$, $0.5648$, and $0.6981$ at $L=10946$, $17711$, and $28657$.
Thus sublinear scaling persists across the three largest sizes.
At the largest size, the $m=2{:}8$ exponent is also sublinear ($0.6470$), whereas $m=4{:}12$ gives $1.0792$.
The smaller sizes and higher-wavevector windows therefore do not support a single power law throughout.
These results support the class-III assignment in the main text over the sampled low-wavevector range.
Finite-size effects cannot be excluded, and neither a unique limiting exponent nor a thermodynamic class-III phase is established.
Figure~\ref{fig:filling-windows} retains the $N_{\mathrm e}\pm1$ dependence at C explicitly.
In particular, the unresolved $N_{\mathrm e}-1$ case at the largest size has $\delta_F\simeq1.5\times10^{-13}t$ and cannot establish a class.
The central filling remains the main result.

\clearpage

\section{Derivation and scope of the effective single-chain description}
\label{sec:effective}

\subsection{Transverse basis and local diagonalization}
Introduce $C_j=(c_{j,A},c_{j,B})^{\mathsf T}$ and the transverse basis $B_j=T^\dagger C_j$, with
\begin{equation}
  T=\frac{1}{\sqrt{2}}\begin{pmatrix}1&1\\1&-1\end{pmatrix},\qquad
  \theta_j=2\pi\beta j+\phi+\frac{\Delta\phi}{2}.
\end{equation}
The first and second components of $B_j$ have rung energies $+g$ and $-g$, respectively.
The sum and difference of the two onsite potentials give
\begin{equation}
  V_+(j)=\frac{V_{j,A}+V_{j,B}}{2}
  =\lambda\cos\frac{\Delta\phi}{2}\cos\theta_j,\qquad
  v_j=\frac{V_{j,A}-V_{j,B}}{2}
  =\lambda\sin\frac{\Delta\phi}{2}\sin\theta_j.
\end{equation}
Consequently, the exact Hamiltonian in this basis is
\begin{equation}
  H=-t\sum_j(B_{j+1}^\dagger B_j+\mathrm{H.c.})+
  \sum_j B_j^\dagger[V_+(j)I+g\sigma_z+v_j\sigma_x]B_j.
  \label{eq:transverse}
\end{equation}
For $g>0$, define $\rho_j=\sqrt{g^2+v_j^2}$, $\eta_j=\arctan(v_j/g)$, and
\begin{equation}
  R_j=e^{-i\eta_j\sigma_y/2}
  =\begin{pmatrix}\cos(\eta_j/2)&-\sin(\eta_j/2)\\
  \sin(\eta_j/2)&\cos(\eta_j/2)\end{pmatrix}.
\end{equation}
Writing $B_j=R_jD_j$, $D_j=(d_{j,+},d_{j,-})^{\mathsf T}$, diagonalizes the onsite matrix because $R_j^\dagger(g\sigma_z+v_j\sigma_x)R_j=\rho_j\sigma_z$.
It also transforms the hopping.
With $a_j=(\eta_{j+1}-\eta_j)/2$,
\begin{equation}
  R_{j+1}^\dagger R_j=
  \begin{pmatrix}\cos a_j&\sin a_j\\-\sin a_j&\cos a_j\end{pmatrix}.
\end{equation}
The transformed Hamiltonian reads
\begin{equation}
  \begin{aligned}
    H={}&-t\sum_j(D_{j+1}^\dagger R_{j+1}^\dagger R_jD_j+\mathrm{H.c.})\\
    &+\sum_jD_j^\dagger[V_+(j)I+\rho_j\sigma_z]D_j.
  \end{aligned}
  \label{eq:local-rotation}
\end{equation}
This exact transformation separates intrabranch hopping $t\cos a_j$ from interbranch hopping of magnitude $t|\sin a_j|$.

\subsection{Projection and expansion}
Neglecting the off-diagonal hopping in Eq.~\eqref{eq:local-rotation} gives the locally projected upper branch,
\begin{equation}
  H_+^{\mathrm{loc}}=-t\sum_j\cos a_j
  (d_{j+1,+}^\dagger d_{j,+}+\mathrm{H.c.})
  +\sum_j[V_+(j)+\rho_j]d_{j,+}^\dagger d_{j,+}.
  \label{eq:local-projection}
\end{equation}
For $g$ large compared with $t$ and $\lambda$, expanding at fixed $t,\lambda$ yields
\begin{align}
  \rho_j&=g+\frac{v_j^2}{2g}+O(\lambda^4/g^3),\\
  t\cos a_j&=t\left[1-\frac{(v_{j+1}-v_j)^2}{8g^2}\right]
  +O(t\lambda^4/g^4).
\end{align}
After dropping the constant energy $g$ per upper-branch particle, these terms give the effective Hamiltonian in the main text.
The onsite correction is
\begin{equation}
  \frac{v_j^2}{2g}
  =\frac{\lambda^2\sin^2(\Delta\phi/2)}{4g}[1-\cos(2\theta_j)].
\end{equation}
Thus, relative phase changes both the leading AA potential and a second harmonic.
The nonuniform hopping comes from the spatial variation of the local transverse eigenvectors, rather than from an imposed modulation of $t$.

The projection is distinct from exact elimination of the lower branch.
In the block form $H=\left(\begin{smallmatrix}H_{++}&H_{+-}\\H_{-+}&H_{--}\end{smallmatrix}\right)$, eliminating the lower component of a single-particle eigenvector gives
\begin{equation}
  H_+(E)=H_{++}+H_{+-}(E-H_{--})^{-1}H_{-+}.
  \label{eq:schur}
\end{equation}
Equation~\eqref{eq:local-projection} retains only $H_{++}$.
Since $H_{+-}=O(t\lambda/g)$ and the branch separation is $O(g)$ in the strong-coupling limit, the omitted virtual term is $O(t^2\lambda^2/g^3)$.
It can generate additional onsite and longer-range hopping terms.
The truncated model therefore retains terms through $g^{-2}$ at fixed $t,\lambda$, but is not an exact description at moderate $g$.
A local splitting $2\rho_j$ alone does not ensure a gap between the full branch spectra; that separation must be checked for each comparison.
The expansion requires $g>0$ and does not apply to the independent-chain limit $g=0$.

\subsection{Filling and the density observable}
When the lowest $L$ levels are separated from the upper $L$ levels and fully occupied, the effective upper chain contains $N_{\mathrm e}-L$ particles, not $N_{\mathrm e}/2$.
The local unitary transformations preserve the total rung density exactly:
\begin{equation}
  N_j=C_j^\dagger C_j=D_j^\dagger D_j
  =d_{j,+}^\dagger d_{j,+}+d_{j,-}^\dagger d_{j,-}.
\end{equation}
Within the decoupled-branch approximation, a filled lower branch has one particle per rung and no connected density fluctuation.
Thus $\delta N_j=\delta(d_{j,+}^\dagger d_{j,+})$ in that approximation, and the upper-chain structure factor uses the same $1/L$ normalization as the ladder.
For the full ladder, virtual interbranch mixing also changes the mapping of observables.
A unitary block diagonalization $e^{\mathcal S}$ must transform both $H$ and $N_j$, so that the density restricted to the low-energy subspace is $\mathcal P e^{\mathcal S}N_j e^{-\mathcal S}\mathcal P$.
Products of densities can additionally involve virtual excursions outside that subspace.
Such corrections are absent from the projected-density approximation, which therefore need not reproduce the full structure-factor amplitude.

\subsection{Comparison of effective approximations}
\begin{figure}[tbp]
  \centering
  \includegraphics[width=\textwidth]{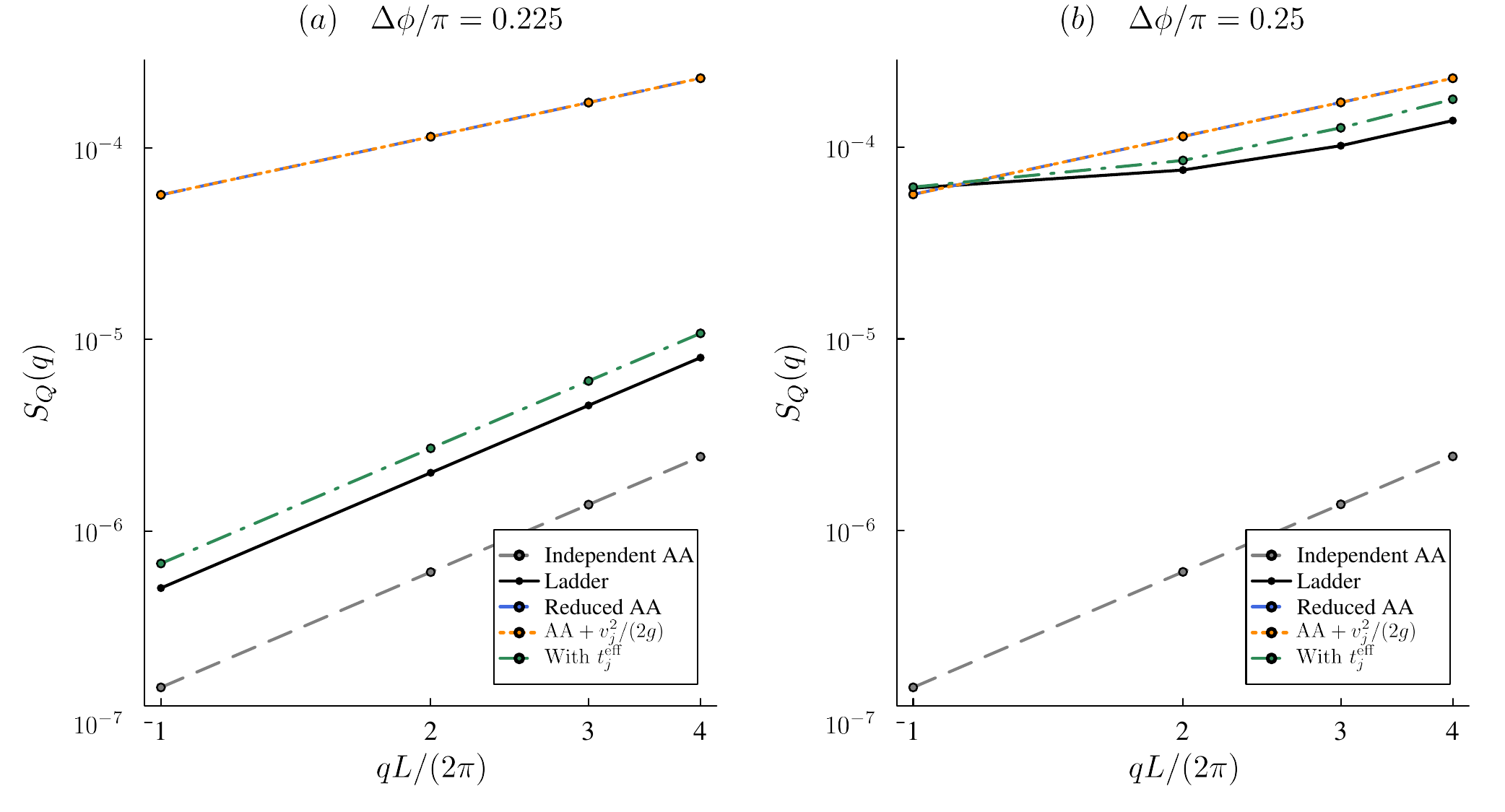}
  \caption{Successive effective approximations at $g/t=3.25$ and (a) $\Delta\phi/\pi=0.225$, (b) $0.250$.
  Curves show independent chains, the full ladder, the reduced-amplitude AA model, the model with the second-harmonic onsite correction, and the hopping-corrected model.
  Only the four modes used for the main-text exponent are shown; lines connect the computed values.}
  \label{fig:effective-stages}
\end{figure}

Figure~\ref{fig:effective-stages} compares the ladder with the reduced-amplitude AA model, the model including the onsite correction $v_j^2/(2g)$, and the model also including $t_j^{\mathrm{eff}}$.
All effective chains contain $N_{\mathrm e}-L=8863$ particles and use the same $1/L$ normalization as the ladder.
The potential-only approximations retain uniform hopping $t$.
The comparison distinguishes the hopping correction from the changes in the onsite potential; agreement near the class-III point is qualitative.

\section{Derivation of the structure factor}
\label{sec:numerics}

\subsection{Projector identities and stable evaluation}
For an occupied Slater determinant define $P_{ii'}=\langle c_{i'}^\dagger c_i\rangle$ and $Q=I-P$, with $i=(j,a)$.
Wick's theorem gives
\begin{equation}
  C_{ii'}=\langle\delta n_i\delta n_{i'}\rangle
  =\delta_{ii'}P_{ii}-|P_{ii'}|^2
  =\delta_{ii'}Q_{ii}-|Q_{ii'}|^2.
  \label{eq:wick}
\end{equation}
For diagonal indices the equality is $P_{ii}(1-P_{ii})=Q_{ii}(1-Q_{ii})$; for off-diagonal indices $Q_{ii'}=-P_{ii'}$.
This permits calculation with all unoccupied orbitals instead of all occupied ones, without an energy cutoff.
Let $X_{(j,a),(k,b)}=j\delta_{jk}\delta_{ab}$ and $D(q)=e^{-iqX}$.
Summing Eq.~\eqref{eq:wick} with the density Fourier factors yields
\begin{align}
  S_Q(q)&=\frac{1}{L}\operatorname{Tr}[PD(q)(I-P)D(q)^\dagger]\\
  &=\frac{1}{L}\sum_{\mu\in\mathrm{occ},\,\nu\in\mathrm{unocc}}
  |\langle\mu|D(q)|\nu\rangle|^2.
  \label{eq:overlap}
\end{align}
The latter expression is the occupied--unoccupied overlap form derived in Ref.~\cite{Jeon2026QuantumHU}; no translational symmetry of the state is required.

For the periodic ring, introduce displacement weights
\begin{equation}
  w_{ab}(d)=\sum_{j=0}^{L-1}|Q_{(j,a),(j-d,b)}|^2,\quad
  w(d)=\sum_{ab}w_{ab}(d),\quad d=0,\ldots,L-1,
\end{equation}
with site indices understood modulo $L$.
Since $Q^2=Q$, $\sum_dw(d)=\operatorname{Tr}Q=N_{\mathrm h}=2L-N_{\mathrm e}$.
The total weight obeys $w(d)=w(L-d)$.
Hence
\begin{equation}
  S_Q(q_m)=\frac{1}{L}\sum_dw(d)[1-\cos(q_md)]
  =\frac{2}{L}\sum_dw(d)\sin^2\frac{\pi md}{L},\qquad
  q_m=\frac{2\pi m}{L}.
  \label{eq:stable}
\end{equation}
This nonnegative sum avoids subtracting nearly equal traces at small $q$.
Using $P$ gives the same result: its difference from $Q$ in the weights occurs only on the identical-site diagonal, which is multiplied by zero.
Thus the main-text weight $W_d$, defined with $P$, and the weight $w(d)$ defined here with $Q$ yield the same structure factor; they coincide for $d\ne0$.
Their possible difference at $d=0$ also drops out of the variance kernel below.
These expressions are equivalent representations of the same connected density structure factor.

\section{Layer-resolved and interlayer correlations}
\label{sec:layers}
Define $S_{ab}(q)=L^{-1}\sum_{jk}e^{-iq(j-k)} \langle\delta n_{j,a}\delta n_{k,b}\rangle$.
Hermiticity implies $S_{BA}(q)=S_{AB}(q)^*$ and $S_Q=S_{AA}+S_{BB}+2\operatorname{Re}S_{AB}$.
The real interlayer contribution can be evaluated from $w_X(d)=w_{AB}(d)+w_{BA}(d)$; set
\begin{equation}
  F_s(q)=\frac{1}{L}\sum_dw_s(d)[1-\cos(qd)],\qquad
  (w_A,w_B,w_X)=(w_{AA},w_{BB},w_{AB}+w_{BA}).
\end{equation}
In particular, $F_X$ refers to the sum of both interlayer directions, not to a single off-diagonal component.
In the notation of the main text, $F_A=F_{AA}$, $F_B=F_{BB}$, and $F_X=2\operatorname{Re}F_{AB}$.

To obtain the constant terms, the $AA$ block of $Q^2=Q$ gives $\operatorname{Tr}Q_{AA}=\operatorname{Tr}Q_{AA}^2+ \operatorname{Tr}(Q_{AB}Q_{BA})$.
The same identity holds for $BB$.
Define
\begin{equation}
  c=\frac{\operatorname{Tr}(Q_{AB}Q_{BA})}{L}
  =\frac{1}{2L}\sum_dw_X(d)\geq0.
\end{equation}
Equation~\eqref{eq:wick} then yields exactly
\begin{equation}
  S_{AA}=c+F_A,\qquad S_{BB}=c+F_B,\qquad
  2\operatorname{Re}S_{AB}=-2c+F_X,\qquad
  S_Q=F_A+F_B+F_X.
  \label{eq:layers}
\end{equation}
If $\mathcal N_a=\sum_jn_{j,a}$ denotes the particle number in an entire layer, $Lc=\operatorname{Var}\mathcal N_A=\operatorname{Var}\mathcal N_B$ and $\operatorname{Cov}(\mathcal N_A,\mathcal N_B)=-Lc$.
Thus the constant cancellation is a consequence of fixed total particle number in the presence of particle exchange between layers; it is not specific to class III.
The $q=0$ identity by itself does not establish how $S_Q(q)$ approaches zero at nonzero small momentum.

\section{Particle-number variance}
\label{sec:variance}

\subsection{Exact finite-ring formulas}
For $\mathcal N_{x,\ell}=\sum_{j=x}^{x+\ell-1}N_j$, define
\begin{equation}
  \mathcal V(\ell)=\frac{1}{L}\sum_x
  [\langle\mathcal N_{x,\ell}^2\rangle-
  \langle\mathcal N_{x,\ell}\rangle^2].
\end{equation}
The quantum variance is evaluated before the position average.
Subtracting the square of the position-averaged mean instead would add static density-modulation fluctuations, which are excluded here.
Averaging the connected rung correlator over its origin and inserting its discrete Fourier transform gives
\begin{equation}
  \mathcal V(\ell)=\frac{1}{L}\sum_{m=1}^{L-1}S_Q(q_m)
  \left|\sum_{r=0}^{\ell-1}e^{iq_mr}\right|^2
  =\frac{1}{L}\sum_{m=1}^{L-1}S_Q(q_m)
  \frac{\sin^2(\ell q_m/2)}{\sin^2(q_m/2)}.
  \label{eq:ring-variance}
\end{equation}
The zero mode is absent because the total particle number is fixed.
For $1\leq\ell\leq\lfloor L/2\rfloor$, counting the pairs of rungs at separation $d$ that are split by a window boundary gives the equivalent form
\begin{equation}
  \mathcal V(\ell)=\frac{1}{L}\sum_{d=0}^{L-1}
  \min(d,L-d,\ell)\,w(d).
  \label{eq:weight-variance}
\end{equation}
To see the counting explicitly, put $r_d=\min(d,L-d)$.
The averaged covariance contains a contact term $\sum_dw(d)/L$ and a negative term $-w(d)/L$ at separation $d$.
A window contributes $\ell$ copies of the contact term and $\max(\ell-r_d,0)$ internal pairs for each weight, leaving $\ell-\max(\ell-r_d,0)=\min(\ell,r_d)$.
This expression includes all displacement weights.
An equivalent recurrence is
\begin{equation}
  \mathcal V(0)=0,\qquad
  \mathcal V(\ell)-\mathcal V(\ell-1)=
  \frac{1}{L}\sum_{r_d\geq\ell}w(d).
\end{equation}
The same window kernel applies to each layer component, now retaining its zero mode.
Parseval's identity gives $L^{-1}\sum_m|\sum_re^{iq_mr}|^2=\ell$.
Consequently, if $\mathcal V[F]$ denotes the window sum of $F$,
\begin{equation}
  \mathcal V_A=c\ell+\mathcal V[F_A],\quad
  \mathcal V_B=c\ell+\mathcal V[F_B],\quad
  2\mathcal C_{AB}=-2c\ell+\mathcal V[F_X].
\end{equation}
Here $\mathcal C_{AB}$ is the position-averaged covariance between the two layer populations in the same window.
The terms proportional to $\ell$ cancel in $\mathcal V_A+\mathcal V_B+2\mathcal C_{AB}$ exactly.

\subsection{Long-wavelength scaling}
The relation between HU classes and number fluctuations \cite{Torquato2018Hyperuniform} can be obtained with the normalization used here.
For $S_Q(q)\simeq A|q|^\alpha$ over the momenta controlling a long window, replace the discrete sum by an integral and use $|\sum_re^{iqr}|^2\simeq2(1-\cos q\ell)/q^2$ at small $q$.
For $0<\alpha<1$ this gives
\begin{align}
  \mathcal V(\ell)&\simeq\frac{2A}{\pi}\ell^{1-\alpha}
  \int_0^\infty\frac{1-\cos x}{x^{2-\alpha}}\,dx+B\\
  &=\frac{A}{\Gamma(2-\alpha)\cos(\pi\alpha/2)}
  \ell^{1-\alpha}+B.
  \label{eq:power-variance}
\end{align}
The integral converges in this range; short-distance contributions enter $B$ and subleading terms.
For $\alpha=1$, a small-$q$ cutoff yields $\mathcal V(\ell)\simeq(2A/\pi)\ln\ell+B$.
For $\alpha>1$, the infrared contribution is integrable and saturation is consistent with class I; its limiting value is not fixed by $A$ alone.
These statements concern a scaling regime and are not exact substitutes for Eq.~\eqref{eq:ring-variance} at arbitrary $\ell/L$.

For logarithmic scaling on a periodic ring, a useful finite-size approximation replaces $\ell$ by the chord length $d_L(\ell)=(L/\pi)\sin(\pi\ell/L)$.
Expressed relative to a reference window $\ell_0$, this gives
\begin{equation}
  \mathcal V_{\mathrm{II}}(\ell)-\mathcal V_{\mathrm{II}}(\ell_0)
  \simeq\frac{2A}{\pi}\ln\frac{\sin(\pi\ell/L)}{\sin(\pi\ell_0/L)}.
  \label{eq:log-prediction}
\end{equation}
The chord-length replacement is an approximation, not an identity for a general quasiperiodic system.
Subtracting the value at $\ell_0$ eliminates the additive constant; the growth coefficient remains fixed by the small-$q$ amplitude $A$.

\subsection{Predictions shown in the main text}
For the class-II curve in main-text Fig.~2(b), the amplitude is obtained from a fit through the origin, $A=\sum_{m=1}^4q_mS_Q(q_m)/\sum_{m=1}^4q_m^2$.
Equation~\eqref{eq:log-prediction} is anchored at $\ell_0=200$.
For the class-III curve, $A=e^b$ and $\alpha=\alpha_{\mathrm{eff}}$ come from the principal log--log fit; Eq.~\eqref{eq:power-variance} is anchored at the same $\ell_0$.
These choices fix only the additive constant using the calculated variance.

For the class-I curve, the low-wave-number contribution is
\begin{equation}
  \mathcal V_4^{\mathrm{fit}}(\ell)=\frac{2}{L}\sum_{m=1}^4
  A q_m^{\alpha_{\mathrm{eff}}}
  \frac{\sin^2(\ell q_m/2)}{\sin^2(q_m/2)}.
\end{equation}
The factor of two includes both signs of momentum.
The plotted prediction is $\mathcal V(1000)+\mathcal V_4^{\mathrm{fit}}(\ell) -\mathcal V_4^{\mathrm{fit}}(1000)$, which treats the remaining modes as a constant contribution.
It is not a prediction of the saturation value from the small-$q$ exponent alone.

\bibliography{references}